\documentclass[a4paper,11pt]{article}
\usepackage{pos}

\title{Large-$N$ Phase Structure of $q$-Deformed Yang--Mills Theory in 2+1 Dimensions}
\hypersetup{
  pdftitle={Large-N Phase Structure of q-Deformed Yang-Mills Theory in 2+1 Dimensions},
  pdfauthor={Tomoya Hayata, Yoshimasa Hidaka, Hiromasa Watanabe}
}
\graphicspath{{figs/}}
\newcommand{\SUN}{\mathrm{SU}(N)}
\newcommand{\tH}{\lambda_{\mathrm{tH}}}
\newcommand{\ext}{\mathrm{ext}}
\newcommand{\gc}{g_{\mathrm c}}

\author[a,b,c]{Tomoya Hayata}
\emailAdd{hayata@keio.jp}
\affiliation[a]{Department of Physics, Keio University, 4-1-1 Hiyoshi, Yokohama, Kanagawa 223-8521, Japan}
\affiliation[b]{RIKEN Center for Interdisciplinary Theoretical and Mathematical Sciences
(iTHEMS), RIKEN, Wako 351-0198, Japan}
\affiliation[c]{International Center for Elementary Particle Physics, The University of Tokyo, 7-3-1 Hongo, Bunkyo-ku, Tokyo 113-0033, Japan}

\author[d,b]{Yoshimasa Hidaka}
\emailAdd{yoshimasa.hidaka@yukawa.kyoto-u.ac.jp}
\affiliation[d]{Yukawa Institute for Theoretical Physics, Kyoto University, Kitashirakawa Oiwakecho, Sakyo-ku, Kyoto 606-8502, Japan}

\author*[a,e,f,g]{Hiromasa Watanabe}
\emailAdd{hiromasa.watanabe@keio.jp}
\affiliation[e]{Research and Education Center for Natural Sciences, Keio University, 4-1-1 Hiyoshi, Yokohama, Kanagawa 223-8521, Japan}
\affiliation[f]{Graduate School of Science and Technology, Keio University, 3-14-1 Hiyoshi, Yokohama, Kanagawa 223-8522, Japan}
\affiliation[g]{Keio University Sustainable Quantum Artificial Intelligence Center (KSQAIC), Keio University, Minato, Tokyo 108-8345, Japan}

\abstract{
We study a $q$-deformed ${\rm SU}(N)$ Yang--Mills theory in 2+1 dimensions using the lattice Hamiltonian formalism. The deformation introduces a finite level $k$, which truncates representations and allows the theory to interpolate between a confining regime and a topologically ordered regime. Treating $N$, the Yang--Mills coupling $g$, and $k$ as independent control parameters, we analyze the resulting phase diagram in the large-$N$ limit. In particular, we focus on the scaling behavior governed by the 't Hooft coupling and the ratio $k/N$. A variational mean-field analysis shows that the topologically ordered phase can survive at large $N$ when the cutoff level is scaled appropriately with $N$. This result suggests that quantum-group truncations of non-Abelian gauge theories possess a richer continuum and large-$N$ structure than might be expected from observations at $N = 2$ and $3$. Extending the mean-field perspective beyond the present analysis would further clarify the interplay between confinement and topological order and provide useful benchmarks for future quantum-computational studies of gauge theories.
}

\FullConference{The 43rd International Symposium on Lattice Field Theory (Lattice 2026)\\
July 26 to August 1, 2026\\
University of Maryland, College Park, USA\\}

\begin{document}
\maketitle

\section{Introduction}

Lattice gauge theory provides a first-principles framework for studying the nonperturbative dynamics of strongly coupled gauge theories, including quantum chromodynamics (QCD).
In the Hamiltonian formulation, even on a finite lattice, the Hilbert space of a gauge field with a continuous gauge group is infinite dimensional.
A practical challenge is therefore to construct a finite-dimensional approximation to the Hilbert space.
This raises two questions.
How should we truncate the Hilbert space of the gauge fields, and how should we remove the resulting cutoff as we approach the continuum limit?
A naive truncation can easily spoil gauge invariance.
We focus on a $q$-deformation that yields a finite-dimensional Hilbert space by restricting the set of irreducible representations and modifying their fusion rules~\cite{Zache:2023dko,Hayata:2023puo,Hayata:2023bgh}.

We consider $q$-deformed $\SUN_k$ Yang--Mills (YM) theory in $(2+1)$ dimensions.
At finite $k$, the theory has a confined phase at strong coupling and a topological phase at weak coupling.
Thus, taking the weak-coupling limit at fixed finite $k$ yields a ground state with topological order.
To recover ordinary $\SUN$ YM theory in the continuum, we must remove the cutoff while avoiding the topological phase.
At fixed $N$, we expect to achieve this by first taking $k\to\infty$ and then taking the weak-coupling limit $1/g^2\to\infty$.
Previous studies of the phase diagram for $N=2$ and $3$ support this expectation~\cite{Zache:2023dko,Hayata:2023puo,Hayata:2023bgh}.

A natural question is whether this picture persists for general $N$.
In particular, how does the phase boundary depend on $N$, and what becomes of the topological phase in the large-$N$ limit?
We can vary the level $k$ independently of both the number of colors $N$ and the YM coupling $g$.
We can therefore take $N\to\infty$ while holding both the 't~Hooft coupling in lattice units $\tH=g^2N$~\cite{tHooft:1973alw} and the ratio $k/N$ fixed.

In this contribution, we summarize our mean-field analysis of the phase diagram for general $N$, with particular emphasis on its large-$N$ behavior~\cite{Hayata:2026xeo}.

\section{\texorpdfstring{$q$}{q}-deformed Yang--Mills theory}

\subsection{Irreducible representations and fusion rules}

The irreducible representations of $\SUN_k$ are labeled by Young diagrams with at most $k$ columns. Denoting the row lengths by $\lambda_i$, we write
\begin{equation}
  P_k
  = \{\lambda \mid
      k\geq\lambda_1\geq\lambda_2\geq \cdots \geq\lambda_{N-1}\geq\lambda_N=0\},
  \qquad
  |P_k|=\binom{k+N-1}{N-1}.
\end{equation}
Here, $|P_k|$ is the number of irreducible representations of $\SUN_k$.
For $\lambda,\mu\in P_k$, the fusion rule is
\begin{equation}
  \lambda\times\mu=\sum_{\nu\in P_k}N_{\lambda\mu}^{(k)\nu}\,\nu .
\end{equation}
The nonnegative integer $N_{\lambda\mu}^{(k)\nu}$ gives the multiplicity of $\nu$ in the fusion of $\lambda$ and $\mu$.
We omit the superscript $(k)$ below. In the limit $k\to\infty$, the fusion rules reduce to those of $\mathfrak{su}(N)$.

\subsection{Algebraic data}

We compute the fusion coefficients using the Verlinde formula~\cite{Verlinde:1988sn},
\begin{equation}
  N_{\lambda\mu}^{\nu}
  =
  \sum_{\sigma\in P_k}
  \frac{S_{\lambda\sigma}S_{\mu\sigma}S_{\nu\sigma}^{-1}}{S_{\emptyset\sigma}},
\end{equation}
where $\emptyset$ denotes the trivial representation.
The Kac--Peterson formula~\cite{Kac:1984mq} gives the modular $S$-matrix of $\SUN_k$,
\begin{equation}
  S_{\lambda\mu}
  =
  \frac{\mathrm{e}^{\mathrm{i}\pi N(N-1)/4}}{\sqrt{N(k+N)^{N-1}}}
  \sum_{w\in W}(-1)^{\ell(w)}
  \mathrm{e}^{-\frac{2\pi\mathrm{i}}{k+N}
  \langle\mu+\rho,w(\lambda+\rho)\rangle}.
  \label{eq:S-matrix}
\end{equation}
Here $W=S_N$ is the Weyl group, $\ell(w)$ is the length of $w\in W$, and $\rho=(N-1,N-2,\ldots,0)$ is the Weyl vector in partition notation.
We define $\langle u,v\rangle$ as the Euclidean inner product of $u$ and $v$ after projecting both vectors orthogonally onto the hyperplane $\sum_{j=1}^N x_j=0$.
The quantum dimension $d_\lambda$ and the total quantum dimension $D$ are given by
\begin{equation}
  d_\lambda
  =
  \frac{S_{\lambda\emptyset}}{S_{\emptyset\emptyset}}
  =
  \prod_{1\leq i<j\leq N}
  \frac{[\lambda_i-\lambda_j-i+j]}{[j-i]},
  \qquad
  D
  =
  \sqrt{\sum_{\lambda\in P_k}d_\lambda^2},
\end{equation}
where the $q$-number $[x]$ and the deformation parameter $q$ are defined by
\begin{equation}
  [x]
  =
  \frac{q^{x/2}-q^{-x/2}}{q^{1/2}-q^{-1/2}},
  \qquad
  q
  =
  \mathrm{e}^{\frac{2\pi\mathrm{i}}{k+N}} .
\end{equation}
As $k\to\infty$, $[x]\to x$ and $d_\lambda$ reduces to the ordinary
dimension of $\lambda$. The code for computing fusion coefficients
is available on GitHub~\cite{code_HW}.

\begin{figure}[!t]
  \centering
  \includegraphics[width=.215\linewidth]{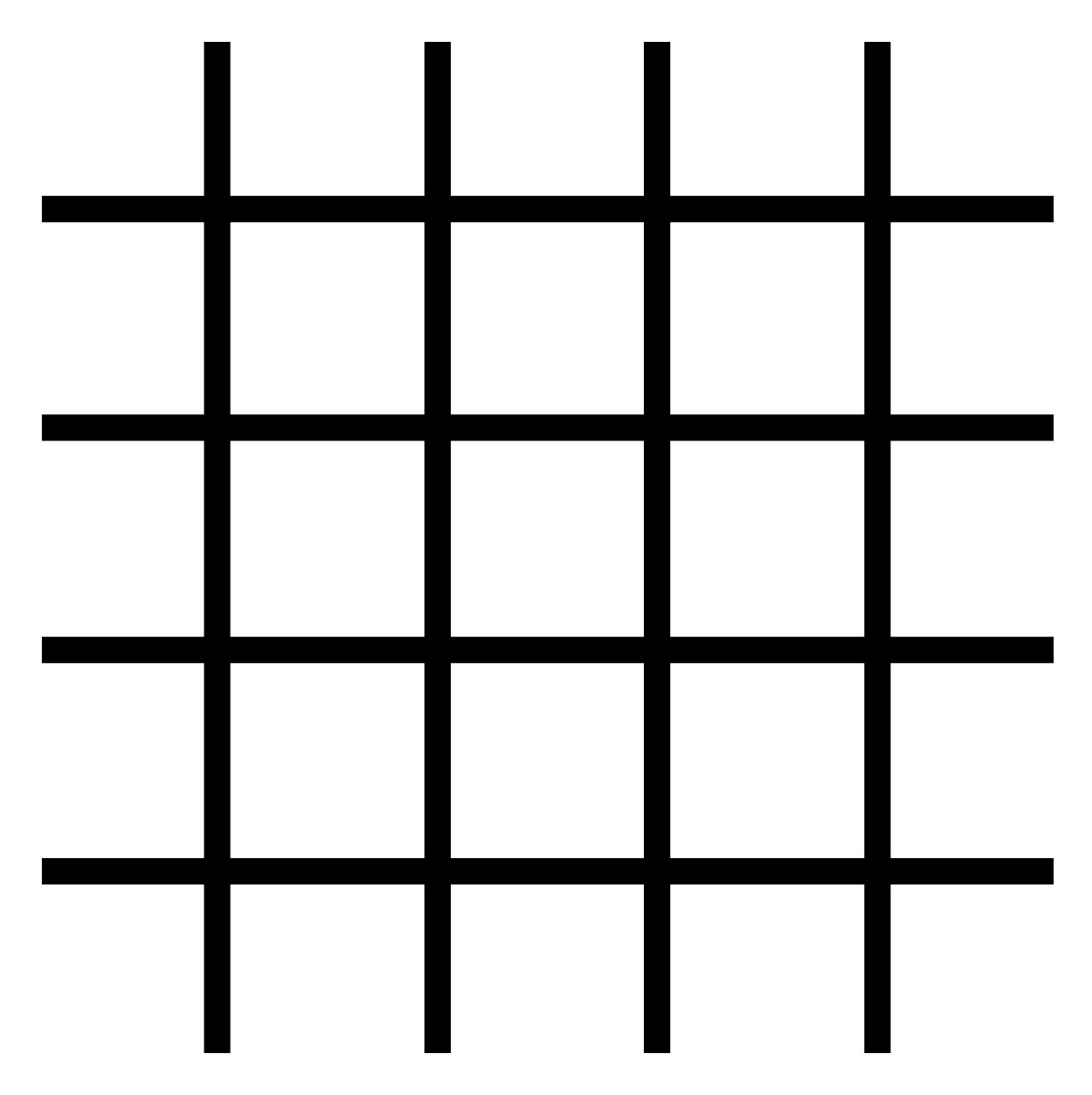}
  \hspace{1.2cm}
  \includegraphics[width=.215\linewidth]{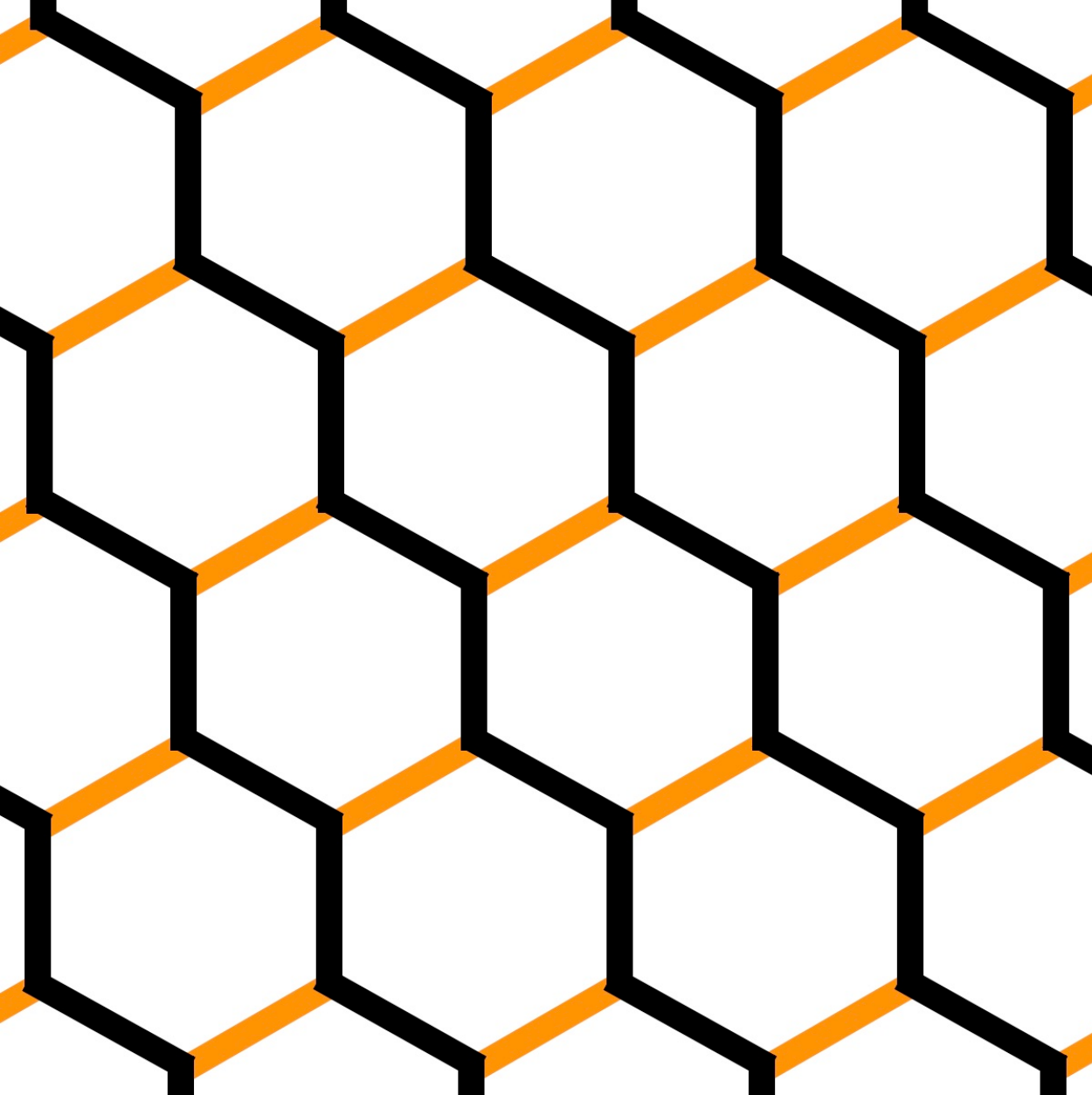}
  \caption{
    Square lattice (left) and its representation as a honeycomb lattice (right). 
    The orange lines are auxiliary lines that carry intermediate representations.
    Only the black edges $\mathcal E'$ contribute to the electric field term.
    }
  \label{fig:lattice}
\end{figure}

\subsection{Kogut--Susskind Hamiltonian}

Networks of Wilson lines span the gauge-invariant Hilbert space~\cite{Robson:1981ws,Hayata:2023puo,Hayata:2023bgh}.
A convenient way to apply the fusion rules is to split each four-valent vertex of the square lattice into two trivalent vertices, as illustrated in Fig.~\ref{fig:lattice}. 
At each trivalent vertex, the fusion of $\lambda$ and $\mu$ into $\nu$ has a multiplicity label $m=1,\ldots,N_{\lambda\mu}^{\nu}$.

Factoring out an overall $g^2$ in lattice units, we write the Kogut--Susskind Hamiltonian~\cite{Kogut:1974ag} as
\begin{equation}
  H_{\mathrm{KS}}
  =
  \frac12\sum_{e\in\mathcal E'}E^2(e)
  -
  \frac K2\sum_{f\in\mathcal F}
  \left(\operatorname{tr}U_{\mathrm{fund}}(f)
  +\operatorname{tr}U_{\overline{\mathrm{fund}}}(f)\right),
  \qquad 
  K=\frac{1}{g^4}.
  \label{eq:H}
\end{equation}
Here $\mathcal F$ denotes the plaquettes of the square lattice.
The electric field $E(e)$ lives on the original edges of the square lattice. 
The Wilson loop operator $\operatorname{tr}U_{\mathrm{fund}}(f)$ acts around the plaquette $f$ in the fundamental representation $\lambda_1=1$, $\lambda_2=\cdots=\lambda_{N-1}=0$.

\section{Mean-field analysis}

\subsection{Variational ansatz}

Starting from the strong-coupling vacuum $|\Omega\rangle$, which satisfies $E^2(e)|\Omega\rangle=0$ on every edge in $\mathcal E'$, we adopt the following mean-field ansatz for the ground state~\cite{Dusuel:2015sta,Zache:2023dko,Hayata:2023bgh}
\begin{equation}
  |\Psi\rangle
  =
  \prod_{f\in\mathcal F}
  \sum_{\lambda_f\in P_k}\psi(\lambda_f)\,
  \operatorname{tr}U_{\lambda_f}(f)|\Omega\rangle,
  \qquad
  \mathcal N(\psi)=\sum_{\lambda_f}|\psi(\lambda_f)|^2=1.
\end{equation}
At fixed finite $k$, this ansatz reproduces the exact ground state in both the strong- and weak-coupling limits.
The choice $\psi(\lambda)=\delta_{\lambda,\emptyset}$ yields the strong-coupling vacuum $|\Omega\rangle$ ($g\to\infty$),
whereas $\psi(\lambda)=d_\lambda/D$ yields the string-net condensed state ($g\to 0$)~\cite{Levin:2004mi,Zache:2023dko}.
We assume translational invariance in the infinite-volume limit with open boundary conditions.
With $V=|\mathcal F|$, the mean-field Hamiltonian density is~\cite{Hayata:2023bgh,Hayata:2026xeo}
\begin{equation}
\begin{split}
  E[\psi,\psi^*]
  &=
  \frac{\langle\Psi|H_{\mathrm{KS}}|\Psi\rangle}{V}
  \\
  &=
  \frac{1}{\mathcal N^2}\sum_{\lambda,\mu,\nu}
  C_2(\nu)N_{\lambda\nu}^{\mu}\frac{d_\nu}{d_\lambda d_\mu}
  |\psi(\lambda)|^2|\psi(\mu)|^2
  -\frac{K}{2\mathcal N}\sum_{\lambda,\mu}
  \psi^*(\lambda)M_{\lambda\mu}\psi(\mu),
\end{split}
\label{eq:energy}
\end{equation}
where $M_{\lambda\mu}=N_{\mathrm{fund}\,\mu}^{\lambda}+N_{\overline{\mathrm{fund}}\,\mu}^{\lambda}$.
For the electric field term, we use the quadratic Casimir invariant of $\SUN$ in the $k\to\infty$ limit
(see also Refs.~\cite{Gross:1993hu,Zache:2023dko}),
\begin{equation}
  C_2(\lambda)
  =
  \frac12\left(nN+\widetilde C_2(\lambda)-\frac{n^2}{N}\right),
  \quad 
  \widetilde C_2(\lambda)=\sum_{j=1}^{N-1}\lambda_j(\lambda_j-2j+1),
  \quad 
  n=\sum_{j=1}^{N-1}\lambda_j .
\end{equation}
Here $n$ is the number of boxes in the Young diagram. 
Note that previous mean-field studies for $N=2$ and 3 used the $q$-deformed quadratic Casimir invariant~\cite{Hayata:2023puo,Hayata:2023bgh}.

\subsection{Stability of the string-net condensed state}

In the topological phase, the mean-field ground state is the string-net
condensed state, as mentioned before.
Assuming a second-order phase transition,\footnote{Note that the possibility of a first-order transition cannot be excluded.
In that case, our analysis determines the limit of local stability of the string-net condensed state, which may differ from the first-order transition point.}
we examine its stability by setting
\begin{equation}
  \psi(\lambda)
  =
  \psi_0(\lambda)+\delta\psi(\lambda),
  \qquad
  \psi_0(\lambda)
  =
  d_\lambda/D .
\end{equation}
We retain $\mathcal N(\psi)$ in the expansion of Eq.~\eqref{eq:energy}.
For complex $\delta\psi(\lambda)$, the second-order perturbation takes the form~\cite{Hayata:2026xeo}
\begin{equation}
  E^{(2)}
  =
  \frac{1}{2}\sum_{\lambda,\mu}\mathbf v(\lambda)^\dagger \mathcal M_{\lambda\mu} \mathbf v(\mu),
  \qquad
  \mathbf v(\lambda)^\top
  =
  \big(\delta\psi(\lambda),\delta\psi^*(\lambda)\big).
\end{equation}
The Hessian is given by
\begin{equation}
  \mathcal M_{\lambda\mu}
  =
  \begin{pmatrix}
    H_{\psi^*(\lambda)\psi(\mu)} & H_{\psi^*(\lambda)\psi^*(\mu)}
    \\
    H_{\psi(\lambda)\psi(\mu)} & H_{\psi(\lambda)\psi^*(\mu)}
  \end{pmatrix},
  \qquad
  H_{\psi_1\psi_2}
  =
  \left.\frac{\partial^2 E}{\partial\psi_1\partial\psi_2}
  \right|_{\psi=\psi_0}.
  \label{eq:Hessian}
\end{equation}
Using the relations
\begin{equation}
  d_\lambda d_\mu
  =
  \sum_\nu N_{\lambda\mu}^\nu d_\nu
  =
  \sum_\nu N_{\lambda\nu}^\mu d_\nu,
  \qquad
  \sum_{\lambda,\nu}N_{\lambda\nu}^\mu d_\lambda d_\nu
  =
  D^2 d_\mu,
\end{equation}
we obtain
\begin{equation}
\begin{aligned}
  H_{\psi(\lambda)\psi(\mu)}
  &=
  2\sum_\nu C_2(\nu)\frac{d_\nu}{D^2}
  \left(N_{\lambda\nu}^\mu-\frac{d_\lambda d_\mu d_\nu}{D^2}\right),
  \\
  H_{\psi(\lambda)\psi^*(\mu)}
  &=
  H_{\psi(\lambda)\psi(\mu)}
  -
  \frac K2 \left(M_{\lambda\mu}-2d_{\mathrm{fund}}\delta_{\lambda\mu}\right),
\end{aligned}
\end{equation}
with $H_{\psi^*\psi^*}=H_{\psi\psi}$ and $H_{\psi^*\psi}=H_{\psi\psi^*}$.

For each $N$ and $k$, we vary $1/g^2$ from weak to strong coupling.
The critical coupling $1/\gc^2$ is the point at which a negative eigenvalue of the Hessian in Eq.~\eqref{eq:Hessian} appears.
Thus, the input for the stability analysis consists of the quadratic Casimir invariants, the quantum dimensions and the fusion coefficients.
Since evaluating the fusion coefficients is computationally expensive, we restrict most of our calculations to $|P_k|\lesssim 3000$.
We can thus investigate a wide range of $k$ for small $N$, while the available range of $k$ decreases as $N$ increases.

\section{Phase diagram at large \texorpdfstring{$N$}{N}}

\begin{figure}[!t]
  \centering
  \includegraphics[width=.492\linewidth]{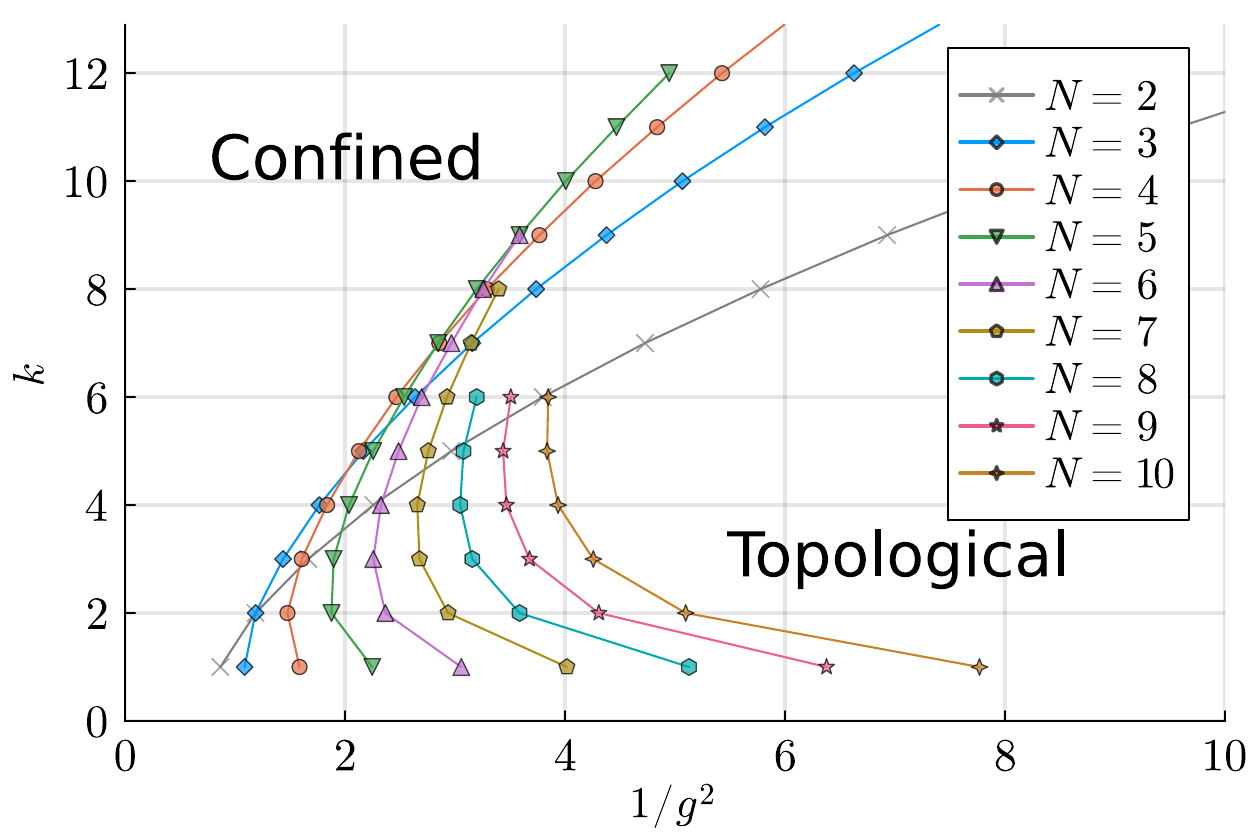}
  \includegraphics[width=.492\linewidth]{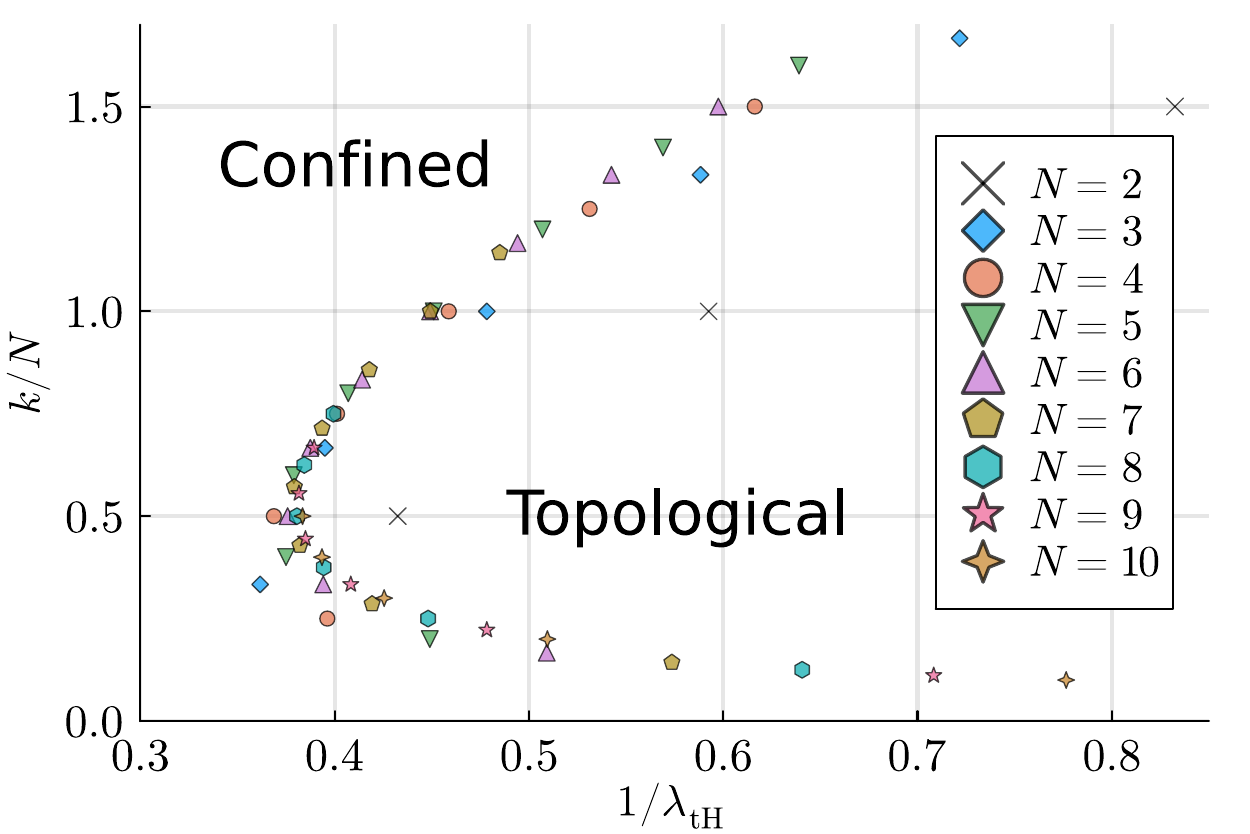}
  \caption{
    Phase diagram of $\SUN_k$ YM theory for $2\leq N\leq10$ in the $(1/g^2,k)$ plane (left) and the $(1/\tH,k/N)$ plane (right). Each point gives the critical coupling at a fixed $N$ and $k$.
    From Figs.~1 and 2 of Ref.~\cite{Hayata:2026xeo}.
    }
\label{fig:map}
\end{figure}

Figure~\ref{fig:map} shows the phase boundary obtained from the stability analysis.
As shown in the left panel, the phase diagram for $N=3$ agrees qualitatively with that of the previous mean-field analysis~\cite{Hayata:2023bgh}.
For $N\geq4$, we find a reentrant phase boundary.
As $k$ decreases from large values, $1/\gc^2$ first decreases, reaches a minimum at $k>1$, and then increases again, so that the confined phase extends toward weaker coupling at small $k$.
This extension becomes more pronounced as $N$ increases.
No such reentrant behavior is apparent for $N=2$ or $3$.

The right panel shows the same phase boundaries in terms of the
inverse 't~Hooft coupling $1/\tH$ and the ratio $k/N$.
Except for $N=2$, the critical lines lie in a narrow band, particularly for $k/N \gtrsim 0.5$. In this region, $1/\gc^2$ increases monotonically with $k$ at fixed $N$. 
In contrast, for $k/N\lesssim0.5$, the confined phase extends toward weak coupling as $k$ decreases.
We first discuss the origin of the broad confined phase at $k=1$ and then examine the phase boundary in the 't~Hooft large-$N$ limit.

\subsection{Phase structure at small \texorpdfstring{$k$}{k}}

\begin{figure}[!t]
\centering
  \includegraphics[width=.492\linewidth]{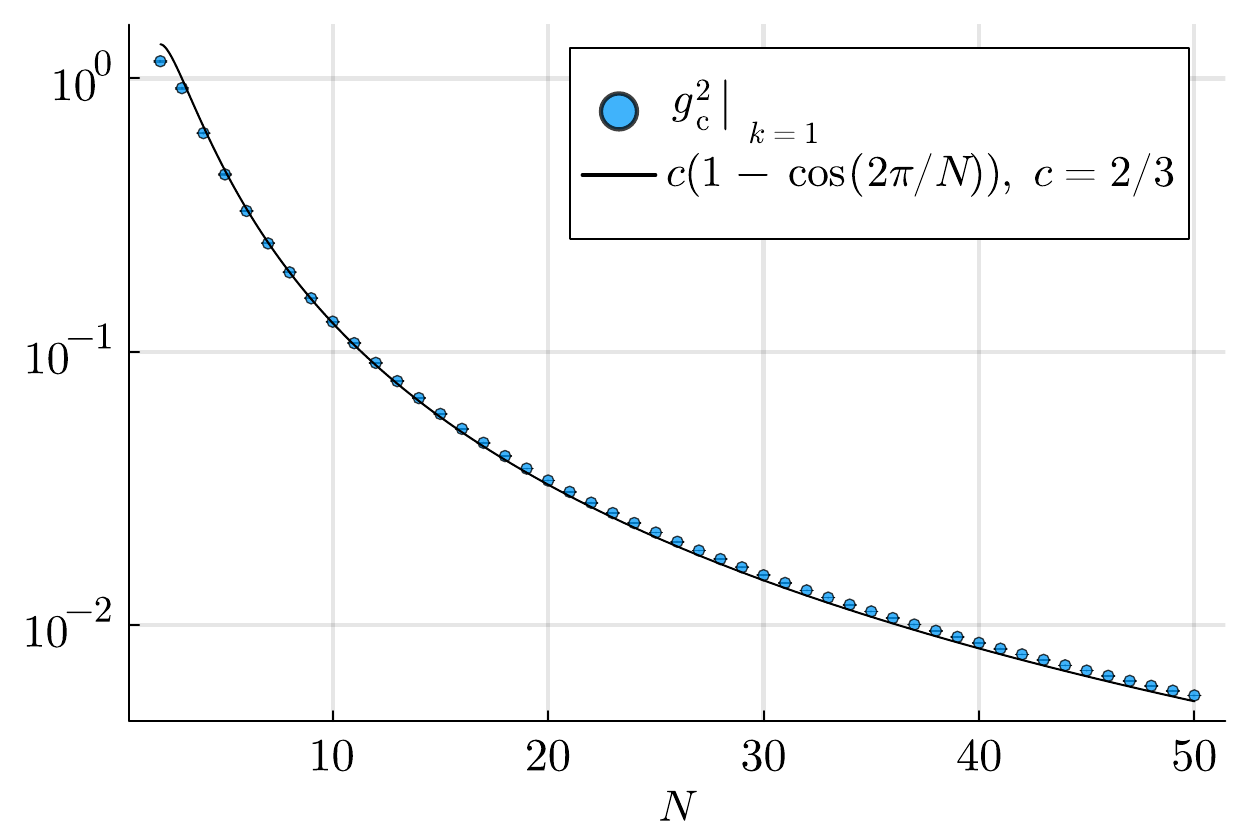}
  \includegraphics[width=.492\linewidth]{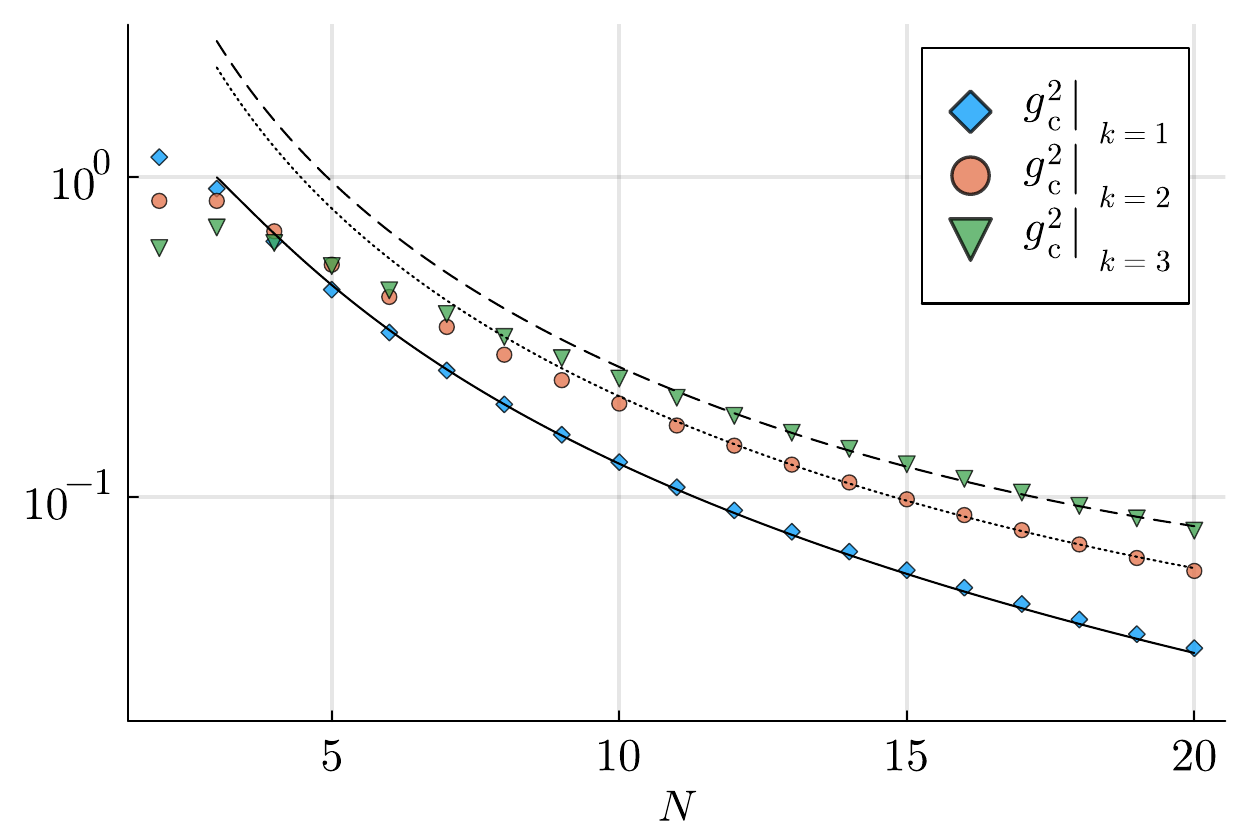}
  \caption{Critical coupling $\gc^2$ for $k=1$ and $2\leq N\leq50$ (left) 
    and for $k=1,2,3$ and $2\leq N\leq20$ (right).
    The solid line is a guideline for $k=1$. 
    The dotted and dashed lines show the fits for $k=2$ and $3$. 
    From Figs.~3 and 4 of Ref.~\cite{Hayata:2026xeo}.
    }
\label{fig:fixed}
\end{figure}

At $k=1$, the allowed Young diagrams are single columns with $n=0,\ldots,N-1$ boxes.
The quantum dimensions and fusion rules are
\begin{equation}
  d_{\lambda^{(n)}} = 1,
  \qquad
  \lambda^{(n)} \times \lambda^{(m)}
  =
  \lambda^{((n+m)\bmod N)} .
\end{equation}
The labels $n$ specify the string types in the string-net description.
The fusion rules are identical to those of $\mathbb{Z}_N$ gauge theory, which motivates a comparison of their phase structure.
A naive large-$N$ limit of $\mathbb{Z}_N$ gauge theory leads to compact $\mathrm U(1)$ gauge theory, which has only a confining vacuum in $(2+1)$ dimensions~\cite{Polyakov:1975rs,Polyakov:1976fu}.

The left panel of Fig.~\ref{fig:fixed} compares our mean-field results
at $k=1$ with the following expression reported in Ref.~\cite{Bhanot:1980pc}
for the critical coupling of $\mathbb Z_N$ gauge theory,
\begin{equation}
 \left.\gc^2(N)\right|_{k=1}=\frac23
 \left(1-\cos\left(\frac{2\pi}{N}\right)\right).
\end{equation}
This expression is shown as a solid line and agrees remarkably well with our mean-field results.
It implies the large-$N$ scaling $\gc^2\sim N^{-2}$.

The expansion of the confined phase with increasing $N$ is not limited to $k=1$.
String types with $d_\lambda>1$ appear at $k=2$, and for $N\geq3$, fusion multiplicities $N_{\lambda\mu}^{\nu}\geq2$ first appear at $k=3$.
Despite these changes in the fusion rules, $\gc^2$ decreases with $N$ for $N\geq3$ at both $k=2$ and $3$, as shown in the right panel of Fig.~\ref{fig:fixed}.
Thus, the confined phase extends toward weaker coupling in both cases.

To quantify the $N$ dependence of $\gc^2$ over the range studied, we fit the data for $k=2$ and $3$ to
\begin{equation}
 \left.\gc^2(N)\right|_k=
 \left(c_2^{(k)}N^2+c_4^{(k)}N^4\right)^{-1}.
\end{equation}
For $k=2$ we obtain $c_2^{(2)}=0.0506(5)$ and $c_4^{(2)}=-2.3(2)\times10^{-5}$, and for $k=3$ we obtain $c_2^{(3)}=0.0419(6)$ and $c_4^{(3)}=-2.8(3)\times10^{-5}$.

The phase boundary also lacks symmetry under $N\leftrightarrow k$.
Level-rank duality relates the fusion rules and quantum dimensions of $\SUN_k$ and $\mathrm{SU}(k)_N$~\cite{Nakanishi:1990hj}.
The quadratic Casimir $C_2(\lambda)$ in the electric field term of Eq.~\eqref{eq:energy}, however, does not respect this duality.
The critical coupling is therefore determined dynamically by the competition between the electric field term and the Wilson loop term, even at small $k$.

\subsection{Phase structure in the 't~Hooft large-\texorpdfstring{$N$}{N} limit}

\begin{figure}[!t]
  \centering
  \includegraphics[width=.492\linewidth]{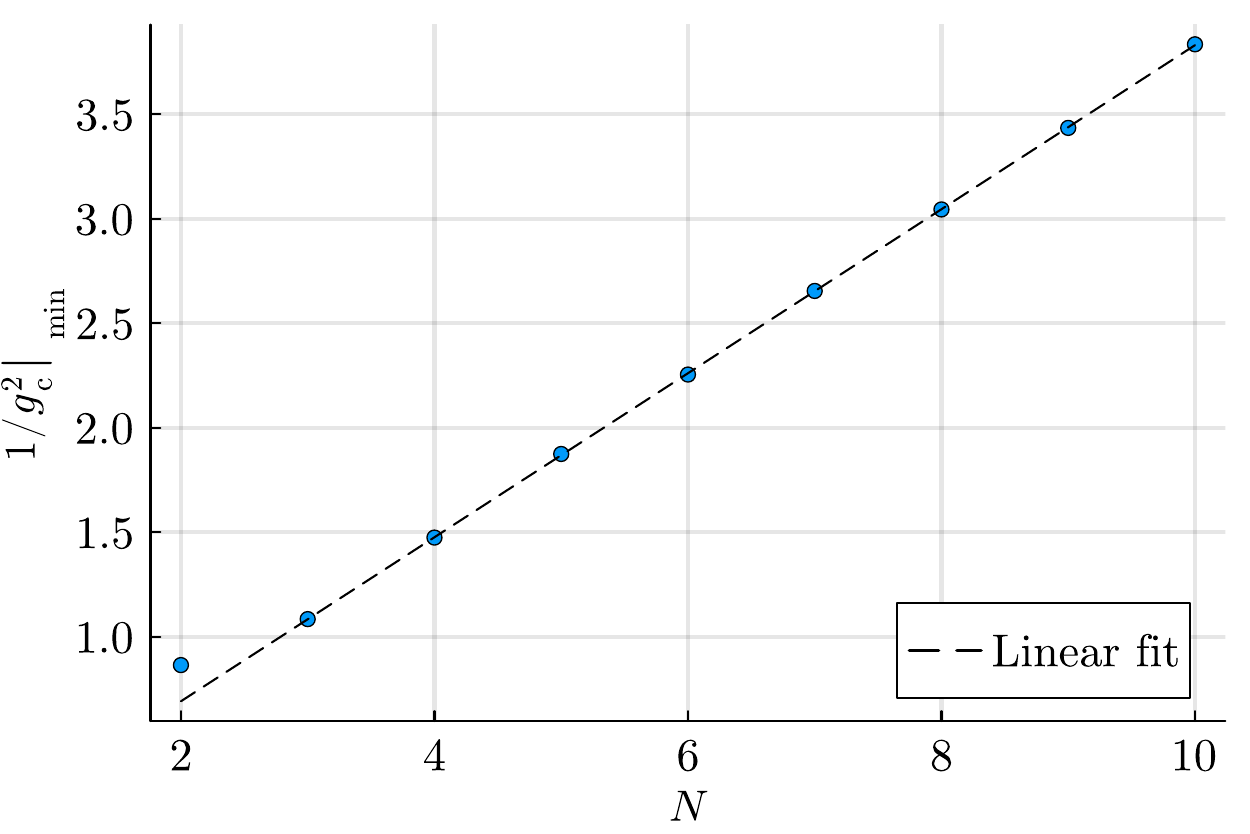}
  \includegraphics[width=.492\linewidth]{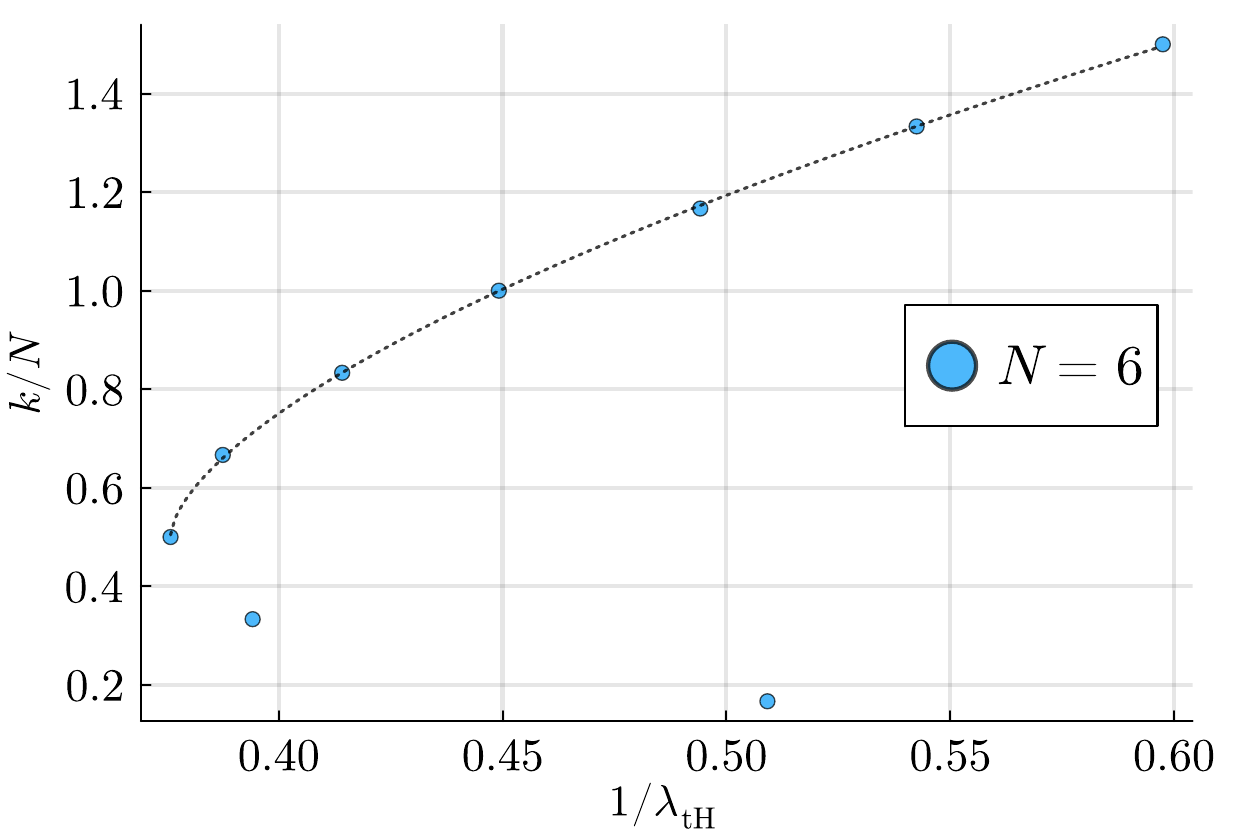}
  \caption{Minimum of $1/\gc^2$ as a function of $N$ (left) 
    and the phase boundary for $N=6$ in the $(1/\tH,k/N)$ plane (right).
    The dashed line shows the linear fit for $N\geq3$. The dotted line shows the fit for $k\geq k_{\ext}$. 
    From Fig.~5 and the $N=6$ panel of Fig.~6 of Ref.~\cite{Hayata:2026xeo}.
    }
\label{fig:min}
\end{figure}

To study the large-$N$ behavior of the phase boundary, we consider the minimum of the inverse critical coupling at each $N$,
\begin{equation}
  \left.\frac{1}{\gc^2(N)}\right|_{\mathrm{min}}
  =
  \min_k\left(\frac{1}{\gc^2(N,k)}\right).
\end{equation}
As shown in the left panel of Fig.~\ref{fig:min}, the minimum grows linearly with $N$ for $N\geq3$. 
The fit gives
\begin{equation}
  \left.\frac{1}{\gc^2(N)}\right|_{\mathrm{min}}
  = c_1 N + c_0,
  \qquad 
  c_1=0.3918(8), 
  \qquad 
  c_0=-0.090(5).
\end{equation}
Thus the minimum of the inverse critical 't~Hooft coupling,
$\left.1/\tH\right|_{\mathrm{min}}= \left.1/(\gc^2N)\right|_{\mathrm{min}}$, 
is nearly independent of $N$.

\begin{table}[htbp]
  \centering
  \caption{Cutoff $k_{\ext}$ minimizing $1/\gc^2$ and the ratio $k_{\ext}/N$. From Table~I of Ref.~\cite{Hayata:2026xeo}.}
  \label{tab:kext}
  \begin{tabular}{c|ccccccccc}
    \hline
    $N$          & 2   & 3    & 4   & 5   & 6   & 7    & 8   & 9    & 10  \\
    \hline
    $k_{\ext}$   & 1   & 1    & 2   & 2   & 3   & 4    & 4   & 5    & 5   \\
    $k_{\ext}/N$ & 0.5 & 0.33 & 0.5 & 0.4 & 0.5 & 0.57 & 0.5 & 0.56 & 0.5 \\
    \hline
  \end{tabular}
\end{table}

Table~\ref{tab:kext} lists the corresponding cutoff $k_{\ext}(N)$ and the ratio $k_{\ext}/N$.
For $6\leq N\leq10$, this ratio stays close to $0.5$.
The extremal point $(1/\tH,k/N)\simeq(0.39,0.5)$ therefore provides a reference point for taking the continuum limit.

For $k\geq k_{\ext}$, we fit the phase boundary using essentially the same ansatz as in the $\mathrm{SU}(3)_k$ analysis~\cite{Hayata:2023bgh},
\begin{equation}
  \frac{k(\tH)}{N}
  =
  A\left(\frac{1}{\tH}-\frac{1}{\lambda_0}\right)^B
  +
  \frac{k_{\ext}}{N} + C .
\end{equation}
The right panel of Fig.~\ref{fig:min} shows the fit for $N=6$.
Since the number of available points for $k\geq k_{\ext}$ decreases with $N$, we perform the fits for $2\leq N\leq7$.
For $3\leq N\leq7$, the fitted values of each parameter are close to one another across different $N$, with $A\simeq 2.6$, $B\simeq 0.6$, and $1/\lambda_0\simeq 0.36$.
The values of $1/\lambda_0$ are also close to the slope $c_1$ of the linear fit to the minima.
These results suggest a well-defined large-$N$ limit at fixed $\tH$ and $k/N$ within the mean-field approximation.

\section{Summary and outlook}

We have studied the large-$N$ phase structure of $q$-deformed $\SUN_k$ YM theory in $(2+1)$ dimensions. 
The variational mean-field ansatz interpolates between the strong-coupling vacuum and the
string-net condensed state. 
From the Hessian in the topological phase, we obtained phase boundaries for $2\leq N\leq10$ and found reentrant behavior for $N\geq4$.
At $k=1$, the confined phase expands with $N$, and the critical coupling shows nearly the same $N$ dependence as in $\mathbb Z_N$ gauge theory.
This expansion persists at $k=2,3$ despite the more intricate fusion rules.
For $k/N\gtrsim0.5$, the critical lines for $N\geq3$ nearly coincide in the $(1/\tH,k/N)$ plane, suggesting that the topological phase
persists at weak coupling as $N\to\infty$.
Our results suggest that the basic picture established for $N=2$ and $3$ persists for general $N$.
At fixed $N$, we expect to recover ordinary $\SUN$ YM theory by first taking $k\to\infty$ and then taking the weak-coupling limit.
For $N\geq4$, however, the reentrant phase structure makes the continuum limit more nontrivial than expected from the $N=2$ and $3$ cases.
When taking $k$ and $1/g^2$ to infinity simultaneously, we must choose a path that avoids the topological phase.

Our mean-field phase boundaries in the infinite-volume limit provide benchmarks for future calculations of ground-state properties, including
those on quantum computers.
As an example of current efforts in quantum simulation, a recent trapped-ion experiment simulated real-time dynamics in the integer-spin
sector of $q$-deformed $\mathrm{SU}(2)_3$ YM theory in $(2+1)$ dimensions~\cite{Hayata:2026rmv}.

Our stability analysis assumes a second-order transition, and the order has yet to be determined for general $N$, even at the mean-field level.
It would be valuable to go beyond the mean-field treatment and to relate the phase diagram to large-$N$ results in the path-integral formalism.
The effects of matter fields and alternative truncation schemes also deserve further study.
In particular, the choice of the quadratic Casimir invariant can affect the phase structure at small $k$.

\section*{Acknowledgments}
This work is supported by JSPS KAKENHI Grant Numbers
JP24K00630 (T.H., Y.H., and H.W.), JP25K01002 (T.H. and Y.H.), and JP24H00975 (Y.H.).
Additional support is provided by JST COI-NEXT Program Grant Number~JPMJPF2221 (T.H. and H.W.)
and JST CREST, Japan, Grant Number~JPMJCR24I3 (Y.H.).

\setlength{\bibsep}{1pt plus 1pt minus 1pt}
\bibliographystyle{utphys-notitle}
\bibliography{ref}
\end{document}